\documentclass[10pt,a4paper,twocolumn]{article}
\usepackage[margin=17mm,top=18mm,bottom=20mm,footskip=11mm]{geometry}
\usepackage{amsmath,amssymb,graphicx,booktabs}
\usepackage[hidelinks]{hyperref}
\makeatletter
\renewcommand\section{\@startsection{section}{1}{0pt}{-2.8ex plus -.5ex minus -.2ex}{1.1ex plus .2ex}{\normalfont\large\bfseries\raggedright}}
\renewcommand\subsection{\@startsection{subsection}{2}{0pt}{-2.1ex plus -.3ex minus -.2ex}{.85ex plus .2ex}{\normalfont\normalsize\bfseries\raggedright}}
\makeatother
\hypersetup{pdftitle={Invariant Neural Closures for Fiber Orientation: Tensor Structure, Realizability, and Admissible Reconstruction},pdfauthor={Majid Rahmanov}}
\newcommand{\II}{I_2}
\newcommand{\III}{I_3}
\newcommand{\sym}{\mathcal S}

\newcommand{\tr}{\operatorname{tr}}
\newcommand{\diag}{\operatorname{diag}}
\newcommand{\dd}{\,\mathrm d}
\newcommand{\norm}[1]{\lVert #1\rVert_F}
\newcommand{\E}[1]{\langle #1\rangle}
\newcommand{\proofend}{\hfill\(\square\)}
\newtheorem{prop}{Proposition}
\begin{document}
\twocolumn[{
\begingroup\centering
{\LARGE\bfseries Invariant Neural Closures for Fiber Orientation\par}
\vspace{4pt}
{\large Tensor Structure, Realizability, and Admissible Reconstruction\par}
\vspace{9pt}
{\large Majid Rahmanov\par}
\vspace{3pt}
{\small\textit{Current affiliation}\quad Dutch Institute for Fundamental Energy Research (DIFFER), Eindhoven, the Netherlands\par}
\endgroup\vspace{9pt}
\begingroup\small\noindent\textbf{Abstract.}\enspace
A neural closure can preserve tensor symmetry, contraction and rotational covariance while predicting moments that no fiber orientation distribution can realize. We analyze an invariant neural closure developed for short-fiber suspensions. It maps two invariants of the second moment to three coefficients of a fourth-order tensor basis. For any network weights, unscaled sigmoid outputs in this representation limit the aligned axial fourth moment to at most $143/175$ and force a negative transverse fourth moment. For a fixed axis of transverse isotropy, the realizable axial fourth moments $k$ at axial second moment $s$ form the interval $s^2\leq k\leq s$. Clipping to this interval gives the closest admissible tensor in Frobenius norm. On a grid of 81 axisymmetric Bingham distributions, the coefficient range alone excludes realizability in 59 cases. The frozen network fails in 65 cases. Projection eliminates these failures and reduces the mean relative Frobenius error from 0.2943 to 0.0390. A projected linear closure achieves 0.0357. Both projections select the same lower bound in 63 cases. These static tests isolate the effect of the physical constraint. A separate analytical calculation shows how the constraint controls the direction of evolution at the boundaries of the axisymmetric state space.
\par\endgroup\medskip
\par\normalsize
\vspace{10pt}
}]
\section{Introduction}
The mechanical response of a short-fiber composite depends on how its fibers align during processing. A simulation of injection molding, for example, must describe how the flow changes the orientation distribution and how this distribution affects the resulting material properties~\cite{r1,r2,r3}. Orientation tensors offer a compact description of this microstructure. Their evolution introduces a closure problem. The rate of change of the second moment depends on the fourth moment, yet many fourth moments can share the same second moment~\cite{r4,r5,r6}.

A simple example illustrates the information lost in the reduction. A uniform distribution on the sphere and equal populations on the three coordinate axes both have second moment $I/3$. Their fourth moments along the first axis are $1/5$ and $1/3$, respectively. A deterministic closure that sees only the second moment must assign the same prediction to both distributions. A more basic question is whether any distribution realizes that prediction.

\subsection*{Scientific contribution}
Majid Rahmanov developed and trained the invariant neural closure in his master's thesis~\cite{thesis} using reference moments from ten homogeneous flows. The design combines two scalar invariants as inputs, a three-neuron hidden layer and three learned coefficients in the invariant-based optimal fitting (IBOF) basis of Chung and Kwon~\cite{r18}. Algebraic reconstruction fixes the other three coefficients so that the predicted fourth moment contracts to the input second moment.

This paper determines which moments that architecture can represent, independently of the fitted weights. We derive sharp bounds at alignment and planar random orientation, then construct the closest realizable fourth moment for a fixed axis of symmetry. Applying the same projection to a linear closure allows us to isolate the contribution of the constraint on a grid of 81 Bingham distributions. We derive the boundary rates for axisymmetric extension.

\section{Orientation dynamics and closure}
\subsection{From single fibers to moments}
Let $p\in\mathbb S^2$ be a unit vector along a rigid axisymmetric fiber. For the velocity gradient $L_{ij}=\partial u_i/\partial x_j$, define $D=(L+L^T)/2$ and $W=(L-L^T)/2$. Jeffery's equation for an isolated ellipsoid of aspect ratio $r$ in a viscous flow is~\cite{r7}
\begin{equation}
 \dot p=Wp+\xi[Dp-(p\cdot Dp)p],
\end{equation}
where $\xi=(r^2-1)/(r^2+1)$. For head--tail symmetric fibers, let $\mu$ be an antipodally symmetric probability measure on the sphere. The second and fourth moments are
\begin{equation}
 \begin{aligned}
 a_{ij}&=\int_{\mathbb S^2}p_i p_j\dd\mu(p),\\
 A_{ijkl}&=\int_{\mathbb S^2}p_i p_j p_k p_l\dd\mu(p).
 \end{aligned}
 \label{eq:moments}
\end{equation}
This convention includes discrete populations and singular limiting states. With isotropic rotary diffusion of strength $D_r$, the material derivative of $a$ satisfies
\begin{equation}
 \begin{aligned}
 \frac{\mathrm Da}{\mathrm Dt}&=Wa-aW+\xi(Da+aD-2A:D)\\
 &\quad+2D_r(I-3a).
 \end{aligned}
 \label{eq:evol}
\end{equation}
Here $(A:D)_{ij}=A_{ijkl}D_{kl}$, with repeated indices summed from 1 to 3. The Folgar--Tucker model sets $D_r=C_I\sqrt{2D:D}$, with dimensionless interaction coefficient $C_I$~\cite{r8}. Reduced orientation kinetics and anisotropic rotary diffusion modify the evolution model~\cite{r9,r10,r11}. The choice of closure for $A$ is a separate modeling decision.

\subsection{Closure approximations}
Early continuum models related anisotropic microstructure to a small set of tensor variables~\cite{r12,r13,r14}. Let $\sym$ average over all 24 index permutations. The three-dimensional linear, quadratic and hybrid closures used here are~\cite{r15}
\begin{align}
 A^L&=-\tfrac{3}{35}\sym(I\otimes I)+\tfrac67\sym(I\otimes a),\label{eq:linear}\\
 A^Q_{ijkl}&=a_{ij}a_{kl},\notag\\
 A^H&=(1-f)A^L+fA^Q,\quad f=1-27\det a.
\end{align}
The linear approximation reproduces isotropy. The quadratic approximation reproduces perfect alignment but generally lacks full permutation symmetry. The hybrid interpolates between these limits. A closure may still be useful in Eq.~\eqref{eq:evol} when it fails a test for a literal fourth moment.

Fitted orthotropic closures use the eigenvalues of $a$ to predict principal-frame components~\cite{r16,r17}. IBOF uses scalar functions of invariants in a symmetric tensor basis~\cite{r18}. Neural closures have been proposed for both orthotropic and component-based representations~\cite{r19,r20}. Retaining higher moments moves the closure problem to a higher order~\cite{r21}.

A different approach selects a probability distribution compatible with the retained moments. Maximum entropy under interior second-moment constraints leads to the Bingham family~\cite{r22,r23,r24}. Exact relations are available for particular Jeffery dynamics and initial distributions~\cite{r25,r26}. Implicit closures, planar realizability analyses and reconstruction studies further illustrate how the choice of unresolved distribution affects the predicted moment~\cite{r27,r28,r29}.

\section{Invariant neural closure}
\begin{figure*}[!t]
\centering\small
\includegraphics[width=.90\linewidth]{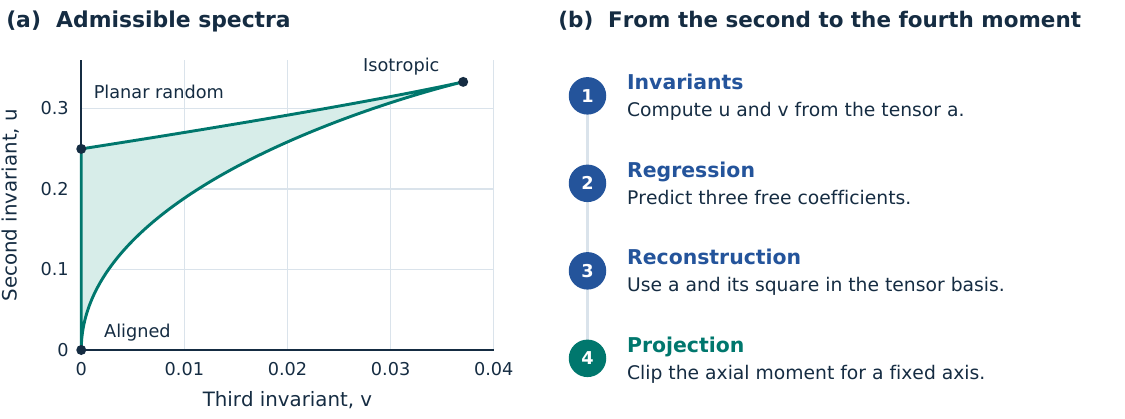}
\caption{The invariant domain and the closure map. Shading indicates feasible spectra, independent of training coverage. The final step in (b) applies to distributions with the axial symmetry defined in Section~\ref{sec:geometry}.}
\label{fig:structure}
\end{figure*}

The symmetric tensor $a$ satisfies $a\succeq 0$ and $\tr a=1$. Its other two principal invariants are
\begin{equation}
 u=\II=\tfrac12[1-\tr(a^2)],\qquad v=\III=\det a.
\end{equation}
They determine its eigenvalues up to permutation through $\lambda^3-\lambda^2+u\lambda-v=0$. Figure~\ref{fig:structure} shows the feasible region. Repeated eigenvalues $(t,t,1-2t)$ give $(v,u)=(t^2(1-2t),2t-3t^2)$ for $0\leq t\leq1/2$. The remaining boundary is $v=0$, $0\leq u\leq1/4$.

Set $b=a^2$. The six-term IBOF-type reconstruction is
\begin{equation}
\begin{aligned}
 \widehat A={}&\beta_1\sym(I\otimes I)+\beta_2\sym(I\otimes a)\\
 &+\beta_3\sym(a\otimes a)+\beta_4\sym(I\otimes b)\\
 &+\beta_5\sym(a\otimes b)+\beta_6\sym(b\otimes b).
\end{aligned}\label{eq:basis}
\end{equation}
The network from the thesis~\cite{thesis} predicts three free coefficients from $x=(u,v)^T$,
\begin{equation}
 (\beta_3,\beta_4,\beta_6)^T=\sigma\big[W_2\sigma(W_1x+b_1)+b_2\big],
 \label{eq:model}
\end{equation}
where $\sigma(z)=(1+e^{-z})^{-1}$. The two layers contain 21 scalar parameters. Appendix~\ref{app:coeff} specifies the other coefficients so that $\widehat A_{ijkk}=a_{ij}$. The normalized symmetrization gives full index symmetry. For every orthogonal $Q$ the resulting map $F$ obeys
\begin{equation}
 F(QaQ^T)_{ijkl}=Q_{ip}Q_{jq}Q_{kr}Q_{ls}F(a)_{pqrs}.
\end{equation}
This follows because $u,v$ are invariant and each basis tensor transforms covariantly. Ling et al.~\cite{r30} used tensor bases to embed invariance in constitutive learning. Ramoa et al.~\cite{r31} learned a correction to the hydrodynamic term for dilute fiber suspensions. Here we test the entire fourth moment, including components that a particular flow may leave unobserved. Since $I,a,b$ are simultaneously diagonalizable, the output also inherits the principal-frame reflection symmetries of $a$. The basis cannot recover arbitrary nonorthotropic fourth-order information.

\section{Realizability and coefficient bounds}\label{sec:geometry}
A fourth moment must contract to $a$ and satisfy the following inequality for every symmetric matrix $M$
\begin{equation}
 A_{ijkl}M_{ij}M_{kl}=\E{(p^TMp)^2}\geq0.
 \label{eq:positive}
\end{equation}
In three dimensions full index symmetry, this operator positivity and unit double trace characterize realizable fourth moments~\cite{r6}. Contraction fixes the second moment and implies normalization when $\tr a=1$. Testing a few diagonal entries alone is insufficient. For axial symmetry we can construct a realizing measure explicitly.

\subsection{The admissible interval at a fixed axis}
Consider a distribution invariant under rotations about a specified axis $e_1$. Write $s=\E{p_1^2}$, $k=\E{p_1^4}$ and $t=(1-s)/2$, so $a=\diag(s,t,t)$. Averaging over the transverse azimuth gives the fourth moment $T(s,k)$ with distinct nonzero component types
\begin{equation}
\begin{aligned}
 T_{1111}&=k,\\
 T_{1122}=T_{1133}&=(s-k)/2,\\
 T_{2222}=T_{3333}&=3(1-2s+k)/8,\\
 T_{2233}&=(1-2s+k)/8.
\end{aligned}\label{eq:T}
\end{equation}
All permutations agree. Components with odd index multiplicities vanish.
\begin{prop}[Sharp interval]\label{prop:interval}
For fixed $0\leq s\leq1$, the tensor $T(s,k)$ is realizable by an antipodally symmetric, axially symmetric probability measure if and only if
\begin{equation}
 s^2\leq k\leq s.\label{eq:interval}
\end{equation}
\end{prop}
\noindent\textit{Proof.} Set $X=p_1^2\in[0,1]$. Jensen's inequality gives $\E{X^2}\geq\E{X}^2$, and $X^2\leq X$ gives the upper bound. For the lower endpoint take $X=s$ almost surely. For the upper endpoint take $X=1$ with probability $s$ and $X=0$ otherwise. Give $p_1$ either sign with equal probability and choose a uniform transverse azimuth. Mixtures of these measures preserve $s$ and realize every intermediate value of $k$.\proofend

The interval collapses at planar random orientation ($s=0$) and alignment ($s=1$). At $s=1/3$ the second moment alone identifies no preferred axis. A covariant map of $a$ alone must then be isotropic and give $k=1/5$, even though a distribution with a separately specified axis may have another $k$ in the interval.

\subsection{An axial formula for the network output}
Let $h=s+t$. For an input $\diag(s,t,t)$, the reconstruction in Eq.~\eqref{eq:basis} is axially symmetric. With $\widehat k=\widehat A_{1111}$, its exact scalar form is
\begin{equation}
 \widehat k=-\frac3{35}+\frac67s+
 \frac8{35}(s-t)^2\big(\beta_3+h\beta_5+h^2\beta_6\big).
 \label{eq:axial}
\end{equation}
To see this, contract the tensor with four copies of a unit vector $n$ and set $z=n_1^2$. In Eq.~\eqref{eq:T} the coefficient of $z^2$ is $(35\widehat k-30s+3)/8$. In Eq.~\eqref{eq:basis}, $n^Tan=t+(s-t)z$ and $n^Tbn=t^2+(s-t)hz$. Only the three products without $I$ contribute to $z^2$. Equating coefficients gives Eq.~\eqref{eq:axial}.

\subsection{Bounds independent of the weights}
\begin{prop}[Range bounds]\label{prop:bounds}
At alignment, every choice of $(\beta_3,\beta_4,\beta_6)$ in the closed cube $[0,1]^3$ gives
\begin{equation}
 \widehat A_{1111}\leq\tfrac{143}{175},\quad
 \widehat A_{2222}=\widehat A_{3333}\leq-\tfrac{12}{175}.
\end{equation}
For planar random orientation with normal $e_1$, $\widehat A_{1111}\leq-9/175$. All three upper bounds are sharp on the closed cube.
\end{prop}
\noindent\textit{Proof.} At $s=1$, substitution of $\beta_5$ from Appendix~\ref{app:coeff} into Eq.~\eqref{eq:axial} gives
\begin{equation}
 \begin{aligned}
 \widehat k&=\frac{27}{35}+\frac8{175}(\beta_3-\beta_6)-\frac8{25}\beta_4,\\
 \widehat A_{2222}&=\frac38(\widehat k-1).
 \end{aligned}
\end{equation}
At $s=0$ the same calculation gives
\begin{equation}
 \widehat k=-\frac3{35}+\frac2{35}\left(\frac35\beta_3-\frac7{10}\beta_4-\frac3{20}\beta_6\right).
\end{equation}
Each expression is maximal at $(1,0,0)$. A logistic output lies in the open cube, so even the closed-cube maxima exclude a realizable moment in both limits.\proofend

At each fixed $s$, substituting $\beta_5$ makes Eq.~\eqref{eq:axial} affine in the three free coefficients. Its maximum over the cube is therefore the maximum at the eight corners. If this value is below $s^2$, increasing the hidden-layer width or changing the weights cannot restore realizability. The test allows independent coefficient choices at every state, so passing it does not ensure that a single network fits all states.

\subsection{Closest admissible reconstruction}
\begin{prop}[Projection]\label{prop:projection}
For a fixed axis and fixed $s$, the unique closest admissible tensor to $T(s,\widehat k)$ within the same symmetry class is
\begin{equation}
 k^\star=\min\{s,\max\{s^2,\widehat k\}\},\qquad A^\star=T(s,k^\star).
 \label{eq:clip}
\end{equation}
For any $k_{\rm ref}\in[s^2,s]$, this operation cannot increase the Frobenius distance to $T(s,k_{\rm ref})$.
\end{prop}
\noindent\textit{Proof.} Counting all ordered entries in Eq.~\eqref{eq:T} gives
\begin{equation}
 \begin{aligned}
 &\norm{T(s,k_1)-T(s,k_2)}^2\\
 &\quad=\left(1+\frac{12}{4}+\frac{18}{64}+\frac6{64}\right)(k_1-k_2)^2\\
 &\quad=\frac{35}{8}(k_1-k_2)^2.
 \end{aligned}
\end{equation}
The minimization is thus scalar Euclidean projection onto a closed interval. Clipping is unique and moves the prediction no farther from any point of that interval.\proofend

Projection preserves contraction. It cannot identify which admissible distribution generated the second moment. For a prescribed axis one could also predict $k=s^2+(s-s^2)\sigma(g)$ directly. A model using only $a$ would additionally have to enforce $k=1/5$ at isotropy to avoid dependence on an arbitrary axis. We do not train such a model here.

\section{Computational assessment}
\subsection{The model reconstructed from the thesis}
The original study~\cite{thesis} reports paired moments for ten prescribed homogeneous flows, a learning rate of 0.01 and 1000 epochs. It records a final mean squared error of $3.1666\times10^{-3}$ and a training time of 94 minutes on a Google Colab T4. The square root of the reported loss is about 0.05627 in the same component units. Interpreting this value as a relative percentage would require a normalization that the record does not establish.

\begin{table*}[!t]
\centering\small
\setlength{\tabcolsep}{10pt}
\caption{Velocity gradients in the thesis (pp.~33--34). The diagonal, shear entries and trace are in $\mathrm{s}^{-1}$. Unlisted off-diagonal entries vanish. $C_I$ is dimensionless.}
\label{tab:flows}
\smallskip
\begin{tabular}{@{}rlcccc@{}}
\toprule
Case & Flow family & $(L_{11},L_{22},L_{33})$ & Shear & $C_I$ & $\tr L$\\
\midrule
1 & Simple shear & $(0,0,0)$ & $L_{12}=1$ & 0.01 & 0\\
2 & Shearing/stretching A & $(-1,-1,2)$ & $L_{12}=20$ & 0.01 & 0\\
3 & Shearing/stretching B & $(-1,-1,2)$ & $L_{12}=1$ & 0.01 & 0\\
4 & Uniaxial elongation & $(2,-1,-1)$ & -- & 0.01 & 0\\
5 & Biaxial elongation & $(1,1,-2)$ & -- & 0.01 & 0\\
6 & Shear/planar elongation A & $(-1,1,0)$ & $L_{13}=10$ & 0.001 & 0\\
7 & Shear/planar elongation B & $(-1,1,0)$ & $L_{13}=1$ & 0.001 & 0\\
8 & Shear/biaxial elongation A & $(17.5,17.5,-35)$ & $L_{13}=35$ & 0.001 & 0\\
9 & Shear/biaxial elongation B & $(10,10,0)$ & $L_{13}=35$ & 0.001 & 20\\
10 & Shear/biaxial elongation C & $(7,7,0)$ & $L_{13}=35$ & 0.001 & 14\\
\bottomrule
\end{tabular}
\end{table*}

The last two gradients in Table~\ref{tab:flows} are incompatible with incompressibility as recorded. The original moment files, solver inputs, complete training program and data split were unavailable for verification. The thesis also illustrates oscillatory predictions in a MATLAB trajectory. Without the underlying histories and solver settings we cannot reproduce the training loss or attribute the oscillations to a particular cause. The tests below use the rounded weights and biases in Appendix~\ref{app:params}. No test state was used to refit them.

\subsection{Distribution-defined reference moments}
We use 81 axisymmetric Bingham densities proportional to $\exp(\kappa p_1^2)$. The concentration $\kappa$ ranges from $-20$ to $20$ in steps of $0.5$. Negative concentrations favor the equator and positive concentrations favor the poles. Integrating out the azimuth gives
\begin{equation}
 \begin{gathered}
 J_m(\kappa)=\int_{-1}^{1}x^m e^{\kappa x^2}\dd x,\\
 s=J_2/J_0,\qquad k=J_4/J_0 .
 \end{gathered}
\end{equation}
Equation~\eqref{eq:T} supplies the complete reference tensor. We evaluate the ratios in double precision using 128-point Gauss--Legendre quadrature, shifting the exponents by their maximum over the nodes. Repeating the calculation with 256 points changes either moment by at most $1.5\times10^{-14}$. The sampled range is $0.0250\lesssim s\lesssim0.9486$. We check both singular limits separately.

For each method we compute $\varepsilon_F=\norm{A_{\rm pred}-A_{\rm ref}}/\norm{A_{\rm ref}}$ over all 81 ordered tensor entries and give every concentration equal weight. For fully symmetric tensors, summing over 15 distinct entries instead requires multiplicities $4!/(n_1!n_2!n_3!)$, where $n_i$ counts occurrences of index $i$. Equal weighting of the distinct entries would change the norm.

\section{Results}
\subsection{Admissibility and static error}
A prediction fails if its maximum absolute symmetry or contraction residual exceeds $10^{-10}$ or its smallest Kelvin--Mandel eigenvalue is below $-10^{-10}$. The six orthonormal basis matrices consist of the three diagonal units and three symmetric off-diagonal pairs with entries $1/\sqrt2$. This tests Eq.~\eqref{eq:positive} on symmetric matrices. We apply Eq.~\eqref{eq:clip} to both the neural and linear maps, which have the required symmetry and contraction.

\begin{figure*}[!t]
\centering\small
\includegraphics[width=.94\linewidth]{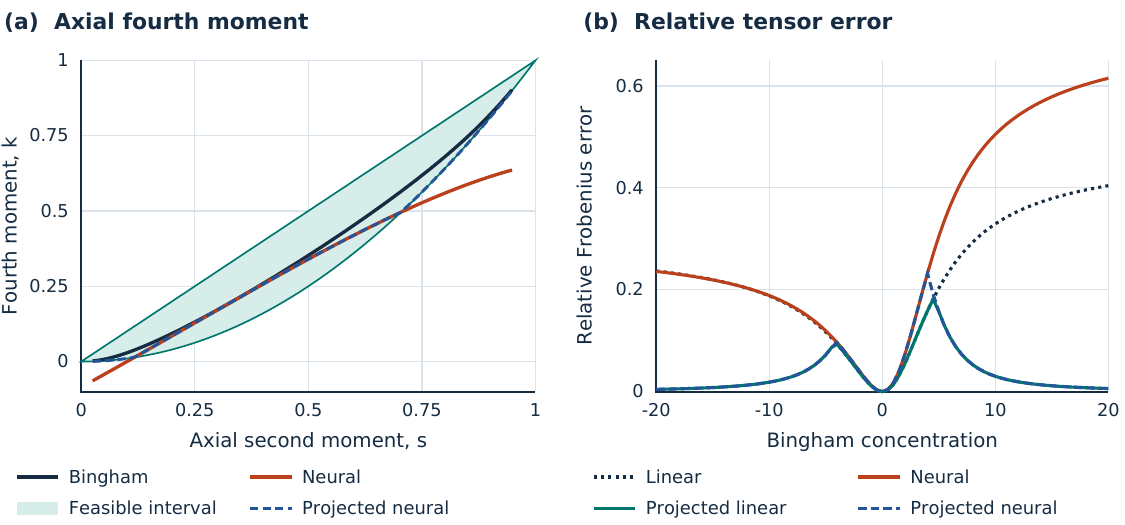}
\caption{Static predictions on the Bingham grid. (a) The shaded region is $s^2\leq k\leq s$. The projected neural curve follows the lower boundary wherever the raw prediction falls below it. (b) Relative Frobenius errors against concentration $\kappa$. Lines connect sampled states. The two projected curves overlap over much of the range.}
\label{fig:benchmark}
\end{figure*}
\begin{table}[!htb]
\centering\small
\setlength{\tabcolsep}{4pt}
\caption{Relative errors and counts of inadmissible fourth moments over the 81 concentrations.}
\label{tab:errors}
\smallskip
\begin{tabular}{@{}lrrr@{}}
\toprule
Closure & Mean $\varepsilon_F$ & Max $\varepsilon_F$ & Failures\\
\midrule
Linear & 0.2211 & 0.4042 & 63/81\\
Quadratic & 0.4093 & 0.6667 & 81/81\\
Hybrid & 0.2364 & 0.4914 & 80/81\\
Neural & 0.2943 & 0.6150 & 65/81\\
Projected linear & 0.0357 & 0.1817 & 0/81\\
Projected neural & 0.0390 & 0.2316 & 0/81\\
\bottomrule
\end{tabular}
\end{table}

The coefficient cube alone forces failure at 59 of the 81 concentrations. For each state, we checked the scalar expression in Eq.~\eqref{eq:axial} against the full tensor reconstruction at all eight corners. At every sampled $\kappa\leq-6$ or $\kappa\geq5.5$, all eight corners give $\widehat k<s^2$ by more than the tolerance. The frozen network fails in six additional cases. Projection removes all 65 failures without increasing any individual error beyond roundoff (Fig.~\ref{fig:benchmark} and Table~\ref{tab:errors}).

Both projected methods give $k^\star=s^2$ at the same 63 states. They also agree at isotropy. Thus only 17 states distinguish the two projected maps at the chosen tolerance. The linear control has a slightly lower mean error. The large improvement over the raw network is attributable mainly to the physical constraint in this family.

\subsection{Limiting states and numerical checks}
At $\kappa=20$, the reference has $s\approx0.948555$ and $k\approx0.902413$. The network predicts $\widehat k\approx0.636034$, below $s^2\approx0.899756$. Clipping reduces the relative error from 0.6150 to 0.0061. At $\kappa=-20$ the predicted axial fourth moment is about $-0.064029$. Projection replaces it by approximately 0.000625 and reduces the error from 0.2359 to 0.0045.

At alignment the network predicts $\widehat A_{1111}\approx0.655377$ and $\widehat A_{2222}=\widehat A_{3333}\approx-0.129234$. For planar random orientation the normal fourth moment is $-0.084842$ to six decimals. Proposition~\ref{prop:bounds} excludes rounding as the cause of these sign violations.

At $a=I/3$ the basis and contraction force
\begin{equation}
 A^{\rm iso}_{ijkl}=(\delta_{ij}\delta_{kl}+\delta_{ik}\delta_{jl}+\delta_{il}\delta_{jk})/15.
\end{equation}
The linear, hybrid and neural maps all recover this value. The quadratic map has relative error $2/3$ there. Its failures throughout the grid reflect the lack of full index symmetry despite operator positivity. The hybrid inherits this issue whenever its quadratic weight is nonzero on this grid.

For 100 independent standard Gaussian $3\times3$ matrices $Z$, we formed $a=ZZ^T/\tr(ZZ^T)$ and tested orthogonal changes of basis using QR factors with a random column sign (NumPy seed 20261018). Maximum absolute component residuals were below $2\times10^{-15}$ for contraction, full permutation symmetry and covariance. The isotropic residual was below $10^{-15}$. These tests check algebraic identities. They do not measure prediction accuracy on general three-dimensional distributions.

\section{Evolution and material response}
\subsection{Axisymmetric extension}
With $D=\diag(d,-d/2,-d/2)$ and $W=0$, Eq.~\eqref{eq:T} gives $(A:D)_{11}=d(3k-s)/2$. The axial component of Eq.~\eqref{eq:evol} becomes
\begin{equation}
 \dot s=3\xi d(s-k)+2D_r(1-3s).\label{eq:scalar}
\end{equation}
We compared this expression with direct contraction at 41 equally spaced $s$ values and 21 equally spaced interpolation fractions between $s^2$ and $s$, including both endpoints. With $d=1$, $\xi=0.9$ and $D_r=0.01$ in consistent time units, the maximum absolute difference was below $10^{-15}$.

For any admissible closure, the rates at $s=0$ and $s=1$ are $2D_r$ and $-4D_r$, respectively. For $D_r\geq0$ the vector field points inward or is tangent at both ends. Under the usual existence and uniqueness assumptions this preserves the interval in continuous time. In contrast, the frozen unprojected prediction gives $\dot s\approx1.03387\,\xi d$ at alignment when $D_r=0$. For $\xi d>0$ the rate points out of the physical interval. Projection restores zero hydrodynamic drift there. A discrete integrator can still leave the interval through time-stepping error.

\subsection{Sensitivity at fixed second moment}
Holding $a$ and the flow fixed, a fourth-moment error $\Delta A$ produces the instantaneous rate error
\begin{equation}
 \begin{aligned}
 \Delta\dot a&=-2\xi\,\Delta A:D,\\
 \norm{\Delta\dot a}&\leq2|\xi|\,\norm{\Delta A}\,\norm{D}.
 \end{aligned}
\end{equation}
The inequality follows by Cauchy--Schwarz. Accumulated trajectory error also depends on feedback through the evolving state and on numerical integration.

Fourth moments enter linear orientation averaging of transversely isotropic elastic properties~\cite{r1,r3}. If the averaged stiffness takes the form $C=c_A A+C_0(a,I)$ with fixed constituent parameters, then $\norm{\Delta C}=|c_A|\norm{\Delta A}$ at fixed $a$. This conditional identity gives no quantitative estimate for a general nonlinear homogenization scheme.

\section{Discussion}
A sigmoid applied directly to a basis coefficient constrains a signed combination of tensor components. Its range need not match the range of any observable. The bounds in Proposition~\ref{prop:bounds} depend on the precise normalization of the tensor basis and on which three coefficients are learned. They do not apply to all invariant networks. Changing or rescaling the output can remove the stated obstruction, but realizability would still require verification.

For a general three-dimensional second moment, the realizability characterization of Bauer, Schneider and B\"ohlke~\cite{r6} suggests minimizing $\norm{A-\widehat A}^2$ over
\begin{equation}
 \begin{aligned}
 \mathcal R(a)=\{A\mid{}& A\ \text{fully symmetric},\ A_{ijkk}=a_{ij},\\
 & A\succeq 0\ \text{in the sense of Eq.~\eqref{eq:positive}}\}.
 \end{aligned}
\end{equation}
This convex problem admits a semidefinite formulation. The interval projection solves the fixed-axis subproblem. We have not implemented a general solver or assessed its cost, differentiability or behavior near rank-deficient inputs.

The grid covers one static family, excluding noncoaxial fourth moments and unsteady shear. Closure performance depends on the application~\cite{r33}. Testing flow predictions requires verified gradients, a documented reference solver, held-out trajectories and matched integration tolerances. Training time alone cannot establish inference cost.

\section{Conclusions}
For the invariant closure studied here, symmetry and contraction coexist with an output range that excludes both aligned and planar random limits. The same restriction forces failure at 59 of 81 sampled Bingham states, independently of training. Projecting the axial fourth moment onto $[s^2,s]$ preserves the second moment and guarantees a nonincreasing tensor error against every admissible reference in the specified symmetry class.

The frozen model's mean relative error falls from 0.2943 to 0.0390. A projected linear closure achieves 0.0357. Their frequent agreement at the lower bound explains why this benchmark gives little evidence of a benefit from the learned coefficients. The interval also enforces consistent boundary rates in axisymmetric extension. Predictive performance in general flows remains open.

\appendix
\section{Contraction-preserving coefficients}\label{app:coeff}
With $u=\II$ and $v=\III$, the coefficients used in the thesis~\cite{thesis} for the normalized basis in Eq.~\eqref{eq:basis} are
\begin{align}
 \beta_1&=\frac35\bigg[-\frac17+\frac{\beta_3}{5}\left(\frac17+\frac47u+\frac83v\right)\notag\\
 &\quad-\beta_4\left(\frac15-\frac8{15}u-\frac{14}{15}v\right)\notag\\
 &\quad-\beta_6\bigg(\frac1{35}-\frac{24}{105}v-\frac4{35}u\notag\\
 &\qquad\qquad+\frac{16}{15}uv+\frac8{35}u^2\bigg)\bigg],\\
 \beta_2&=\frac67\bigg[1-\frac{\beta_3}{5}(1+4u)+\frac75\beta_4\left(\frac16-u\right)\notag\\
 &\quad-\beta_6\left(-\frac15+\frac23v+\frac45u-\frac85u^2\right)\bigg],\\
 \beta_5&=-\frac45\beta_3-\frac75\beta_4-\frac65\beta_6\left(1-\frac43u\right).
\end{align}
For symmetric $B,C$, contraction of $\sym(B\otimes C)$ gives
\[
 \tfrac16\big[(\tr C)B+(\tr B)C+2(BC+CB)\big].
\]
Applying this identity to each term and reducing powers by $a^3=a^2-ua+vI$ yields $\widehat A_{ijkk}=a_{ij}$. Setting the three free coefficients to zero gives $\beta_1=-3/35$, $\beta_2=6/7$ and $\beta_5=0$, recovering Eq.~\eqref{eq:linear}.

\section{Frozen network parameters}\label{app:params}
The thesis describes two hidden units on pp.~44--45. We use three, as specified by the code and fitted weights on pp.~48 and 51--52. Both layers use the logistic function in Eq.~\eqref{eq:model}, with outputs ordered as $(\beta_3,\beta_4,\beta_6)$.
The following matrices give $[W_1\mid b_1]$ and $[W_2\mid b_2]$, respectively. The last column of each contains the biases.
\begingroup\footnotesize
\setlength{\arraycolsep}{2.1pt}
\[
 \begin{bmatrix}
 0.83534038&0.59691731&-0.81654214\\
 -0.93269535&-0.03839723&0.72875572\\
 -0.05208141&0.55661721&-0.72069245
 \end{bmatrix},
\]
\[
 \begin{bmatrix}
 -0.72829564&-0.86303864&0.78092346&0.86884726\\
 -0.15639192&-0.91945223&-0.75955954&0.54420862\\
 -0.05505891&-0.95813275&0.97570594&-0.69102477
 \end{bmatrix}.
\]
\endgroup

\section*{Data, code and tools}
The ancillary files contain the NumPy model, structural tests, benchmark, CSV results, JSON summary and figure script. They reproduce the static analysis without the original training samples or optimizer. Generative AI tools assisted with drafting, mathematical analysis and implementation of the benchmark.

\section*{Acknowledgements}
The author carried out his master's research at the Institut de Recherche Dupuy de L\^ome (IRDL), Universit\'e Bretagne Sud, France. He thanks Julien F\'erec and Gilles Ausias of IRDL and Emmanuel Fr\'enod, Professor of Applied Mathematics at Universit\'e Bretagne Sud, for supervising the project. Julien F\'erec also provided the reference moments used to train the network.

\end{document}